\documentclass[manuscript]{acmart}

\usepackage{makecell}
\usepackage{tabularx}  
\usepackage{multirow}  
\usepackage{array}
\usepackage{booktabs}
\newlength{\tblcol}

\definecolor{DarkBlue}{HTML}{00008B}
\definecolor{green}{rgb}{0.0, 0.65, 0.31}
\definecolor{purple}{HTML}{ae017e}
\definecolor{mediumblue}{rgb}{0.0, 0.0, 0.8}

\newif{\ifhidecomments}
  \hidecommentsfalse 
\ifhidecomments
    \newcommand{\ling}[1]{}
    \newcommand{\yuhan}[1]{}
    \newcommand{\ashok}[1]{}

\else
    \newcommand{\ling}[1]{\textbf{\small\sffamily{\textcolor{green}{[#1 -- Ling]}}}}
    \newcommand{\yuhan}[1]{\textbf{\small\sffamily{\textcolor{purple}{[#1 -- Ashok]}}}}
    \newcommand{\ashok}[1]
    {\textbf{\small\sffamily{\textcolor{red}{[#1 -- Ashok]}}}}
  \fi

\AtBeginDocument{%
  }

\setcopyright{acmlicensed}
\copyrightyear{2018}
\acmYear{2018}
\acmDOI{XXXXXXX.XXXXXXX}
\acmConference[Conference acronym 'XX]{Make sure to enter the correct
  conference title from your rights confirmation email}{June 03--05,
  2018}{Woodstock, NY}
\acmISBN{978-1-4503-XXXX-X/2018/06}

\begin{document}

\title{More Than Addiction: A Sociotechnical Account of Student Dependency on GenAI}


\author{Lingqing Wang}
\email{lwang809@gatech.edu}
\orcid{0000-0001-5888-3545}
\affiliation{%
  \institution{Georgia Institute of Technology}
  \city{Atlanta}
  \country{USA}}

\author{Yuhan Hou}
\email{yhou312@gatech.edu}
\orcid{0009-0009-4885-3102}
\affiliation{%
  \institution{Georgia Institute of Technology}
  \city{Atlanta}
  \country{USA}}

\author{Ashok Goel}
\email{ashok.goel@cc.gatech.edu}
\orcid{0000-0003-4043-0614}
\affiliation{%
  \institution{Georgia Institute of Technology}
  \city{Atlanta}
  \country{USA}}

\renewcommand{\shortauthors}{ et al.}

\begin{abstract}
Rapid adoption of GenAI in higher education has intensified concerns about student dependency. Existing research locates dependency in the individual, overlooking the social environment. A sociotechnical view instead treats dependency as a structural and ambivalent condition of human life. To understand how dependency is formed and enacted in practice, we interviewed 20 university students who regularly used GenAI for learning. Participants described two dynamics closely intertwined with their dependency: social norms and competitive pressure made non-use costly, while sustained use seemed to erode their skills and generate new needs for GenAI. GenAI also became entangled with students' learningn practices, yielding benefits but requiring students to evaluate and repair outputs, protect learning boundaries, and trade privacy for personalization. These findings call for conceptualizing and measuring GenAI dependency in light of its social conditions, and raise ontological, epistemological, and ethical questions about what it means to be a learner in higher education. 
\end{abstract}

\ccsdesc[500]{Human-centered computing~Empirical studies in HCI}
\ccsdesc[100]{Applied computing~Education}

\keywords{Generative AI, Higher Education, Over-Reliance, Dependency, Entanglement, Sociotechnical Systems}

\received{20 February 2007}
\received[revised]{12 March 2009}
\received[accepted]{5 June 2009}

\maketitle

\section{Introduction}
The rapid adoption of generative artificial intelligence (GenAI) for learning and tutoring in higher education has produced both opportunities and concerns. Although GenAI can improve learning outcomes and student engagement \cite{Wu2024,DENG2025105224}, researchers have also warned that it may encourage overreliance and weaken metacognitive engagement \cite{fan2025beware,zhai2024effects}. Despite these concerns, students’ use of GenAI in the wild continues to increase \cite{stephenson2026student, freeman2025student, parker2026longitudinal}, moving from novelty toward widespread adoption \cite{stephenson2026student}. This shift makes it crucial to understand how students actually engage with GenAI within the broader ecology of their academic and everyday lives, complementing research focused on students’ general perceptions of GenAI \cite{smolansky_educator_2023, chan_students_2023, daher_higher_2024, 10.1145/3613904.3642785, ravvselj2025higher} or their experiences within particular courses and activities \cite{kazemitabaar_codeaid_2024, lyu_evaluating_2024, 10.1145/3715336.3735805, fleischmann2025commodification, black_university_2025, wyszynski2025ace, defrancisis_exploring_2025, budhiraja_its_2024}.

A particularly pressing aspect of students' engagement with GenAI is growing dependency and reliance, a phenomenon that has attracted considerable attention \cite{bauer_looking_2025, fan2025beware, holmes2023guidance}, 
and has been documented empirically \cite{jovst2024impact, lyu_evaluating_2024, alimardani_borderline_2025, zheng_students_2025}. However, studies differ widely in how they conceptualize and operationalize dependency, implicitly treating it variously, such as frequent use \cite{jovst2024impact}, or uncritical acceptance of AI outputs \cite{zheng_students_2025}. At the theoretical level, 
most existing theories and models draw on technology-addiction frameworks \cite{li_assistance_2025, 10.1145/3765895, goh2025generative, he_artificial_2026, shen_ai_2026}, which are adapted from other technologies and tend to conceptualize dependency as an individual pathology. Consequently, they provide limited insight into how dependency develops and is experienced within students’ everyday learning practices specifically with GenAI.

A sociotechnical perspective offers a different starting point of dependency as an intrinsic human condition. Theories of distributed cognition \cite{10.1145/353485.353487, hutchins_how_1995, pea1993distributed}, infrastructure \cite{star_steps_1994, star_ethnography_1999, lyu_systematic_2025}, and entanglement \cite{frauenberger_entanglement_2020} suggest that human cognition, action, and learning are continuously constituted through relations with other people, material artifacts, institutions, and infrastructures. From this perspective, dependence is not necessarily an abnormal condition but an intrinsic, ambivalent, and structural feature of human life. Students’ dependency on GenAI can therefore be understood as one manifestation of a broader condition of sociomaterial dependence. Examining this dependency is important not only for determining how extensively students rely on GenAI, but also for understanding what kinds of students these relations help produce and on what terms.

Drawing on these theoretical perspectives, this study analyzes GenAI dependency as students' perceived sustained need to integrate GenAI into their learning process. This conceptualization treats GenAI dependency\footnote{This analytical boundaries are also intended to be consistent with the general meaning of the term: the Oxford English Dictionary defines dependency both as "[t]he relation of a thing (or person) to that by which it is supported" and as a "state of subjection or subordination" \cite{oxford_english_dictionary_dependency_2026}. These two senses mirror the ambivalence of GenAI dependency: being supported by GenAI can enhance students' learning, while becoming subordinate to the tool can undermine it.} as ambivalent: it can have positive as well as negative impacts in learning. We ask: \textit{What are higher education students’ lived experiences of developing a dependency on GenAI, and how do they make sense of it in their everyday learning?} We conducted semi-structured interviews with 20 higher education students who reported using GenAI frequently and described it as playing an important role in their daily lives. The interviews examined participants’ GenAI practices, motivations for use, and anticipated consequences of being unable or choosing not to use it.

Participants described several ways in which GenAI came to feel necessary. The social environments normalize and increasingly expect GenAI use in academic and future workplace contexts. Participants also worried that not engaging with GenAI would put them at a disadvantage relative to peers. Moreover, dependency was perceived to be reinforced over time at the individual level: sustained use reorganizes students’ workflows, contributes to the atrophy of certain skills, and generates new needs that must themselves be sustained through continued GenAI use. Together, these social and individual mechanisms make disengagement increasingly costly.
The findings further show that GenAI has become deeply entangled with students’ learning because of the benefits it provides. Participants incorporated it into their cognitive processes, metacognitive and self-management practices, and social and collaborative learning. However, this entanglement also imposed costs. Students had to invest continuing effort in checking and repairing GenAI outputs, negotiate boundaries to prevent harm in learning, and disclose personal information to receive personalized assistance.

We discuss that these findings demonstrate that GenAI dependency cannot be understood solely as problematic individual pathology. Instead, it can emerge through the interaction between social pressures and the cumulative effects of sustained use. We identify three social factors in fostering dependency, including a “rat-race” dynamic in which competition compels students to use GenAI, sometimes contrary to their intrinsic willingness to use GenAI or not. Those social factors expand current conceptualizations of GenAI dependency, and informs its future measurement.
We further discuss the broader implications of normalizing GenAI in higher education, drawing further on theories of entanglement \cite{frauenberger_-action_2016,verbeek_cyborg_2008, verbeek_beyond_2015, verbeek_morality_2008}. Ontologically, students’ entanglement with GenAI may reshape their sense of self and complicate assumptions about the individual as the primary unit of analysis in higher education. Epistemologically, making GenAI part of the background infrastructure of learning raises questions about what counts as legitimate knowing and learning. These ontological and epistemological challenges bring ethical and political concerns: it requires higher education institutions to reconsider the kinds of persons they seek to cultivate—particularly when students are encouraged to think with, depend on, and routinely disclose personal data to commercial, for-profit GenAI companies. Based on these discussion, we provided institutional level implications in response to GenAI dependency.

Taken together, this study makes three contributions to sociotechnical human–AI interaction and AI in education. First, it provides an empirical account of higher education students’ in-the-wild engagement with GenAI in everyday learning, focusing particularly on extensive users and dependent relations. Second, it deepens current understandings of GenAI dependency by identifying the roles of social factors and the compounding effects of sustained use, with implications for future conceptualization and measurement. Third, it reframes dependency as a sociotechnical phenomenon and discusses the ontological and epistemological challenges as well as ethical and political concerns that accompany the normalization of GenAI entanglement in higher education. In response to these challenges and concerns, institutional implications were provided.

\section{Related Work}
In this section, we first provide an overview of research on students' engagement with GenAI in higher education, highlighting a gap in understanding this engagement through students' lived experiences (Sec. \ref{lit_engagement}). We then review research on GenAI dependency (Sec. \ref{lit_problematic}). While much of this work frames dependency as problematic, drawing on addiction-based frameworks that focus narrowly on individuals, we build on an emerging line of research that situates dependency within the broader sociotechnical ecology of higher education. Finally, we introduce theories that view dependency as both inherent to human life and sociotechnical, shaped by and in turn shaping the conditions in which people live (Sec. \ref{lit_condition}).
\subsection{Student Engagement with GenAI in Higher Education}
\label{lit_engagement}
GenAI has been appropriated, or envisioned as being appropriated, for a wide range of students' academic activities in higher education, alongside challenges and concerns regarding academic integrity, reduced learning outcomes, declining critical thinking, data privacy, and more \cite{malinka_educational_2023, farrokhnia_swot_2024, smolansky_educator_2023, 10.1145/3613904.3642785, belkina_implementing_2025, harvey_dont_2025, raihan_large_2025}.
Meanwhile, higher education students' GenAI usage has continued to increase \cite{stephenson2026student, freeman2025student, parker2026longitudinal}, moving from a novelty to near-universal adoption \cite{stephenson2026student}. As GenAI becomes the background of students' studying, what students actually do with it, and how they account for it, becomes correspondingly more important to understand.

A large body of research elicits students' own assessments of GenAI's opportunities and challenges \cite{smolansky_educator_2023, chan_students_2023, daher_higher_2024, 10.1145/3613904.3642785, ravvselj2025higher}, and the results of which converge closely. For example, across focus groups and participatory design sessions with active ChatGPT users \cite{10.1145/3613904.3642785},
and surveys of undergraduate and postgraduate students spanning disciplines \cite{chan_students_2023}, students consistently name efficiency, availability, and personalized, immediate support as benefits, and hallucination, algorithmic bias, opacity, privacy, academic integrity, and the erosion of their own learning and long-term intellectual development as costs. Overall, the benefits and concerns students identified largely aligned with those reported by other stakeholders.

Models were also built to understand what predicts GenAI use at scale \cite{strzelecki_use_2024, baek_chatgpt_2024, mohamed2025generative, jasrai2026extending}.
\citet{strzelecki_use_2024} adapts an established technology-acceptance framework and finds performance expectancy, i.e.,  expecting a technology to improve one's performance on a task, to be a direct and significant predictor of behavioral intention to use ChatGPT.
Regression models by \citet{baek_chatgpt_2024} locate use in societal structures and student characteristics:  higher-income students viewed ChatGTP more positively than lower-income peers, and non-native English speakers used it for writing more frequently than native speakers. 

While this research provides understanding of the overall trends in students' GenAI usage, they provide limited understanding of individual's practice. Most empirical study about students' GenAI usage evaluates purpose-built LLM systems in experimental or classroom settings, typically bounded to a single task: coding assistance \cite{lyu_evaluating_2024, kazemitabaar_codeaid_2024} , writing support \cite{tate2025incorporating, jelson_empirical_2026}, music analysis  \cite{10.1145/3772363.3798900}, feedback provision  \cite{singh_bridging_2024} and and microelectronics instruction \cite{10.1145/3772318.3793705}. Such systems often aim to harness the benefits of LLMs while reducing potential harms, as in an LLM-powered programming assistant that delivers technically correct responses without revealing code solutions \cite{kazemitabaar_codeaid_2024}.

A smaller line examining students' engagement with commercial GenAI in situ, mostly examining students from specific classes where GenAI use is permitted, and the researchers are often the instructors of those classes \cite{10.1145/3715336.3735805, fleischmann2025commodification, black_university_2025, wyszynski2025ace, defrancisis_exploring_2025, budhiraja_its_2024}. \citet{black_university_2025} analyzed students' written reflections on their AI use in the final projects of a general education course. \citet{10.1145/3715336.3735805} interviewed graduate students in an applied HCI course on interactive device design and derived use cases spanning the design process. 
While these studies offer more insight into students' actual use, they remain largely restricted to specific course contexts and the learning activities within them, and do not account for how students use GenAI across settings in their daily practice.

Taken together, prior research has clarified how students perceive the benefits and risks of GenAI, what factors predict adoption at scale, and how students use GenAI within particular activities or course contexts. However, less is known about how individual students actually engage with GenAI across the broader ecology of their academic and everyday lives. To address this gap, we conducted in-depth interviews that foreground students’ own accounts of GenAI use as part of their lived experience.

\subsection{GenAI Dependency as Problematic} 
\label{lit_problematic}
A growing concern in higher education is that students’ use of GenAI may develop into problematic dependency or reliance \cite{bauer_looking_2025, fan2025beware, holmes2023guidance}. Empirical studies have begun to document this concern across learning contexts \cite{jovst2024impact, lyu_evaluating_2024, alimardani_borderline_2025, zheng_students_2025}, but the meaning of dependency or reliance varies in practice.
In software development education, for example, \citet{jovst2024impact} infer reliance from patterns of use and learning outcomes: students who used LLMs more frequently for code generation and debugging tended to receive lower final grades, suggesting that reliance on LLMs for critical thinking-intensive tasks may hinder students’ ability of independent problems solving. In similar settings, reliance has also been identified through students’ prompting behaviors, such as copying and pasting assignment questions directly into GenAI systems as a quick-fix strategy rather than engaging with the underlying logic of the problem \cite{lyu_evaluating_2024}. 
Other studies frame reliance as accepting GenAI suggestions even when they are incorrect or irrelevant \cite{alimardani_borderline_2025}, or incorporating GenAI-generated content despite fabrication or inaccuracy \cite{zheng_students_2025}.
In real-time classroom debates, \citet{zhang_breaking_2025} characterize dependency as students skipping parts of the thinking process, reducing opportunities for deeper understanding and reflection, and showing resistance to new ideas.

Recent work has attempted to conceptualize and measure GenAI dependency more systematically. Much of this research draws on addiction-oriented perspectives \cite{li_assistance_2025, 10.1145/3765895, goh2025generative, he_artificial_2026, shen_ai_2026}, treating GenAI dependency as an individual-level deficiency and often adapting concepts from studies of gaming, smartphone, or social media addiction.
For example, \citet{li_assistance_2025} distinguishes between functional dependency, which concerns inappropriate trust in LLMs, and existential dependency, which is associated with addictive attachment. From this perspective, dependency may involve withdrawal symptoms, such as anxiety or irritability when users attempt to reduce or discontinue GenAI use. 
Similarly, \citet{goh2025generative}  conceptualize GenAI addiction through dimensions such as salience, where GenAI becomes a dominant focus of an individual’s life; compulsive use, where individuals feel unable to moderate their interaction with GenAI; and withdrawal.

Although addiction-based frameworks provide a starting point to measure GenAI dependency, they also risk overpathologizing students’ use of GenAI, and reproducing patterns about other technology, overlooking the specific conditions around GenAI.
In response, some scholars have begun to examine GenAI dependency through the design and use characteristics of GenAI systems. \citet{10.1145/3765895} argue that dependency on GenAI may be adaptive, context-dependent, or rooted in emerging forms of human-technology interaction. Building on psychological theories and the design features of GenAI, they distinguish between instrumental dependency, which centers on cognitive task support, and relational dependency, which concerns the social uses of AI \cite{10.1145/3765895, yankouskaya2025can}.  
Similarly, \citet{10.1145/3613904.3642785} note that students are concerned not only about cognitive overreliance on AI, but also about growing social dependency, which may reduce communication skills and limit opportunities to interact with peers and instructors during collaborative work.

Another emerging direction is to situate GenAI dependency within students’ learning contexts. \citet{zhang_you_2024} find that academic stress may contribute to AI dependency by prompting students to seek support from tools such as ChatGPT as a way to alleviate pressure. In interviews and focus groups with medical educators, \citet{alhur_paradox_2025} further show that AI dependency is not only shaped by psychological, cognitive, technological, or individual factors, but also by institutional conditions such as heavy workloads and time constraints. These studies suggest that dependency should not be understood only as a personal failure of self-control, but also as a situated response to learning demands, tool affordances, and educational environments. 

Building on the emerging threads of research that broaden the scope of analysis from individuals to the technology and broader contexts, 
we address these gaps through an exploratory qualitative study of how students experience, interpret, and negotiate GenAI dependency within their situated higher education ecology.

\subsection{GenAI Dependency as Human Condition} 
\label{lit_condition}
Although dependency is often characterized as problematic, deficient, or harmful to human independence, as shown in the preceding discussion of GenAI in higher education, it can also be understood as an intrinsic, ambivalent, and structural condition of human life. Human cognition, action, and learning are continuously shaped through relations with other people, material artifacts, institutions, and infrastructures. From this perspective, students’ dependency on GenAI reflects a broader human condition of socio-material dependence.

Distributed cognition offers one way to conceptualize this condition. It argues that cognition does not reside solely inside the individual mind, but is distributed across people, artifacts, representations, and environments \cite{10.1145/353485.353487, pea1993distributed}. Applied to human-technology interaction, this perspective expands the unit of analysis from the individual learner to the functional relationships among the human and non-human elements that participate in cognitive activity \cite{10.1145/353485.353487, hutchins_how_1995}. 
Learning, therefore, is not simply an internal mental process. It is socially constructed through interaction with others and materially mediated through designed artifacts, including abstract representations, physical tools, and computer interfaces \cite{pea1993distributed}. 
In this sense, students’ cognitive processes have always depended on social and material supports, from teachers, peers, books, pen and paper, to the internet and search engines \cite{pea1993distributed, heersmink_internet_2016}. 
GenAI dependency can therefore be situated within a longer history of mediated cognition, rather than treated as an entirely new deviation from independent learning.

At a broader socio-technical level, dependency is also infrastructural. Everyday activities are sustained by systems that often remain invisible, including electricity, internet connectivity, institutional routines, platform architectures, and the labor of maintenance workers \cite{star_steps_1994, star_ethnography_1999, lyu_systematic_2025}. 
Infrastructure studies therefore show that human agency is always embedded in larger socio-technical arrangements. People act through systems that enable, constrain, and normalize particular forms of dependence. As AI becomes increasingly integrated into everyday life, society can be understood as a hybrid society in which humans engage in continuous and long-term interaction with AI systems to satisfy certain needs \cite{carli_human-agent_2024}. 
Recognizing dependency as structural does not mean treating it as neutral. \citet{malgieri_digital_2025} 
argue that digital dependency can be created, sustained, and exploited by digital platforms that gatekeep access to need satisfiers and shape users through algorithmic influence and addictive design. Such systems may not only respond to human needs, but also reshape desires, habits, and expectations \cite{malgieri_digital_2025} . In this sense, dependency can become problematic when it is organized around platform interests rather than human flourishing. 

Entanglement theories further provide an even more radical account of this issue. Technologies are not external tools but co-constitute the societies, shaping practices, subjectivities, and what it means to be human \cite{frauenberger_-action_2016, verbeek_cyborg_2008, verbeek_beyond_2015, verbeek_morality_2008}. Students’ dependency on GenAI therefore can be examined not only as a kind of learning process, but also as a process through which particular kinds of students are being formed.

Together, this thread of research shifts examination of GenAI dependency at an individual level to the broader sociotechnical scope: how such dependency shapes what kinds of students higher education produces, and on what terms.

\section{Method}
To understand how students' frequent GenAI engagement is motivated and enacted within their situated social and environmental contexts, we conducted a semi-structured interview study with 20 university students who reported using GenAI frequently and described it as playing an important role in their daily lives. Our study qualified for exempt review by our institution’s Institutional Review Board (IRB), which still requires a review. Accordingly, all study procedures were reviewed and approved by the IRB.

\subsection{Recruitment}
\label{method_recruit}
Participants were recruited through posters displayed across the campus of the researchers' institution, a public research university in the United States. Interested students completed a short screening survey covering demographics (age, gender, race/ethnicity, degree level, field of study), self-reported frequency of GenAI use, and open-ended questions about their typical uses of GenAI and how important these tools were to them.

Prior work indicates that disclosing AI use can carry social costs and invite negative evaluation \cite{adnin_examining_2025, reif2025evidence, zhang_secret_2025, Ling2026underreporting}. We therefore avoided the terms "reliance" and "dependency" in recruitment materials and interview questions, since their negative connotations risked discouraging participation and candid reporting. We instead described use in neutral, behavioral terms (e.g., frequency of use), and probed the roles participants perceived GenAI to play, rather than lexically asking whether participants felt dependent. 
Although this choice aligns with our conceptualization of dependency as ambivalent, the neutral framing, together with the social desirability bias \cite{antin_social_2012,bergen_everything_2020}, may have skewed our data away from more negative experiences of GenAI dependency to more intentional engagement with GenAI.

Specifically, we applied a criterion-based eligibility rule: respondents were invited to interview only if they reported using GenAI on at least four days per week and indicated GenAI as at least somewhat important in their open-ended question. The four-day threshold was chosen to distinguish use that had become a routinized part of everyday life from use that remained occasional or tied to specific assignments. This let us recruit information-rich cases: participants for whom GenAI use was an established daily practice and who could therefore speak in depth about sustained use, its motivations, and its accumulated consequences. Frequency of use and perceived importance served as sampling criteria. In interpreting the interviews, we considered evidence of a recurring, perceived need in a particular learning activity or setting, including participants’ accounts of what they expected would become harder to sustain without GenAI. Among eligible participants, we prioritized invitations to maximize variation in gender, race and ethnicity, degree level, and field of study.

The final sample comprised 20 students, evenly split by gender (10 women, 10 men). Participants identified as Asian (n = 8), White/Caucasian (n = 8), Black/African American (n = 1), and multiple races (n = 2); one participant preferred not to disclose (n = 1). Further demographic details are provided in Table \ref{tab:demo}.

\subsection{Interview Procedure}
Interviews were conducted one-on-one over Microsoft Teams and lasted 60–90 minutes. The interview guide explored five areas: (1) current practice — which GenAI tools participants used, for what tasks, and how these fit into their daily routines; (2) motivations for initial adoption and for continued use; (3) how participants characterized their relationship with GenAI and its perceived consequences; (4) anticipated future use; and (5) the broader social and environmental context of their use. We also asked participants what would happen if they no longer had access to GenAI. The guide was piloted within the research team and 2 additional participants and refined before the main study.

Before each session, participants reviewed the consent form and provided written and verbal informed consent, including consent to audio recording. Participants were informed that they could skip any question or withdraw at any time. Each participant received a gift card prorated at \$25 per hour.

Sessions were transcribed using Teams' built-in transcription and then corrected against the audio by the research team; no other AI tools were used in transcription or analysis. Transcripts were pseudonymized prior to analysis, with direct identifiers and incidental identifying details removed. All recordings and transcripts were stored in IRB-approved, access-controlled institutional cloud storage accessible only to members of the research team.

\subsection{Data Analysis}
The first two authors analyzed the transcripts using reflexive thematic analysis \cite{braun2019reflecting, braun2024critical}. We each familiarized ourselves with the full corpus and open-coded all transcripts independently. We then met regularly to share and discuss our coding. Consistent with the assumptions of reflexive thematic analysis, we treated divergence between our readings as an interpretive resource rather than as a reliability problem to be resolved; we did not use consensus coding or calculate inter-rater agreement. Through successive rounds of discussion we generated candidate themes, reviewed them against the coded extracts and the full dataset, and collapsed, split, and renamed them until we arrived at the final structure.

\subsection{Positionality Statement}
\label{positionality}
To contextualize our findings, we reflect on our positions in relation to GenAI in higher education. Our team includes graduate students and senior faculty at an R1 university in the United States. Our backgrounds span HCI research, research on AI technologies for education, and teaching in higher education; most of us were trained in STEM fields, and some also have training in non-STEM fields. We are also directly involved in GenAI integration at our institution: some of us teach or serve as teaching assistants, while others take courses as students. At our institution, GenAI tools are widely discussed and used. Our views on students' use of GenAI range from encouraging open exploration to serious concerns about GenAI's social impacts.

These positions shaped our study in several ways. For example, although student authors conducted all interviews and no participants were enrolled in courses that the authors taught or assisted with, our shared institutional affiliation may still have made participants reluctant to share uses they considered inappropriate, adding to the social desirability concerns noted in Sec. \ref{method_recruit}. Moreover, because GenAI is so widely discussed and used at our institution, GenAI use may have seemed normal to participants and to us alike, making it appear less concerning in both their accounts and our interpretation.

\begin{table*}[t]
  \caption{Participant demographics and generative AI usage.}
  \label{tab:demo}
  \begin{tabular*}{\textwidth}{@{\extracolsep{\fill}} c l l c l c l @{}}
    \toprule
    \textbf{ID} & \textbf{Level} & \textbf{Field} & \textbf{Age} & \textbf{Freq.} & \makecell[l]{\textbf{Prompts} \\ \textbf{Per Day}} & \makecell[l]{\textbf{Hour Per Day}} \\
    \midrule
    P01 & Undergrad & Computer Science & 19 & Multiple/day & 50--100 & 2--4 hours \\
    P02 & Doctoral & Information & 24 & Multiple/day & 5--10 & $<$30 mins \\
    P03 & Undergrad & Mechanical Engineering & 18 & Multiple/day & 10--20 & 30 mins--1 hr \\
    P04 & Doctoral & Digital Media & 29 & Multiple/day & 5--10 & 1--2 hours \\
    P05 & Master's & Digital Media & 23 & 4--6/week & 5--10 & 30 mins--1 hr \\
    P06 & Master's & Computer Science & 23 & Multiple/day & 20--50 & 1--2 hours \\
    P07 & Undergrad & Computer Science & 21 & Multiple/day & 50--100 & 2--4 hours \\
    P08 & Undergrad & Computational Media & 21 & Multiple/day & 5--10 & 30 mins--1 hr \\
    P09 & Undergrad & Mechanical Engineering & 22 & Multiple/day & 20--50 & $>$4 hours \\
    P10 & Undergrad & Industrial Engineering & 19 & 4--6/week & 10--20 & 1--2 hours \\
    P11 & Undergrad & Computer Science & 18 & Multiple/day & 50--100 & 2--4 hours \\
    P12 & Master's & Data Science & 27 & Multiple/day & 10--20 & 2--4 hours \\
    P13 & Undergrad & Computer Science & 19 & Multiple/day & 50--100 & 1--2 hours \\
    P14 & Undergrad & Computer Science & 21 & Multiple/day & 10--20 & 1--2 hours \\
    P15 & Undergrad & Business Administration & 21 & Multiple/day & 5--10 & $<$30 mins \\
    P16 & Master's & Computer Science & 25 & Multiple/day & 20--50 & 30 mins--1 hr \\
    P17 & Doctoral & Robotics & 27 & Multiple/day & 50--100 & 2--4 hours \\
    P18 & Undergrad & Computer Science & 21 & Multiple/day & 20--50 & 30 mins--1 hr \\
    P19 & Undergrad & Biomedical Engineering & 20 & Multiple/day & 10--20 & 1--2 hours \\
    P20 & Master's & Operations Research & 25 & Multiple/day & 20--50 & 1--2 hours \\
    \bottomrule
  \end{tabular*}

\Description{A seven-column table of demographics and generative AI usage for 20 participants. Columns are participant ID, academic level, field of study, age, usage frequency, prompts per day, and hours per day. Row by row: P01, Undergraduate, Computer Science, age 19, multiple times per day, 50 to 100 prompts, 2 to 4 hours. P02, Doctoral, Information, age 24, multiple times per day, 5 to 10 prompts, under 30 minutes. P03, Undergraduate, Mechanical Engineering, age 18, multiple times per day, 10 to 20 prompts, 30 minutes to 1 hour. P04, Doctoral, Digital Media, age 29, multiple times per day, 5 to 10 prompts, 1 to 2 hours. P05, Master's, Digital Media, age 23, 4 to 6 times per week, 5 to 10 prompts, 30 minutes to 1 hour. P06, Master's, Computer Science, age 23, multiple times per day, 20 to 50 prompts, 1 to 2 hours. P07, Undergraduate, Computer Science, age 21, multiple times per day, 50 to 100 prompts, 2 to 4 hours. P08, Undergraduate, Computational Media, age 21, multiple times per day, 5 to 10 prompts, 30 minutes to 1 hour. P09, Undergraduate, Mechanical Engineering, age 22, multiple times per day, 20 to 50 prompts, more than 4 hours. P10, Undergraduate, Industrial Engineering, age 19, 4 to 6 times per week, 10 to 20 prompts, 1 to 2 hours. P11, Undergraduate, Computer Science, age 18, multiple times per day, 50 to 100 prompts, 2 to 4 hours. P12, Master's, Data Science, age 27, multiple times per day, 10 to 20 prompts, 2 to 4 hours. P13, Undergraduate, Computer Science, age 19, multiple times per day, 50 to 100 prompts, 1 to 2 hours. P14, Undergraduate, Computer Science, age 21, multiple times per day, 10 to 20 prompts, 1 to 2 hours. P15, Undergraduate, Business Administration, age 21, multiple times per day, 5 to 10 prompts, under 30 minutes. P16, Master's, Computer Science, age 25, multiple times per day, 20 to 50 prompts, 30 minutes to 1 hour. P17, Doctoral, Robotics, age 27, multiple times per day, 50 to 100 prompts, 2 to 4 hours. P18, Undergraduate, Computer Science, age 21, multiple times per day, 20 to 50 prompts, 30 minutes to 1 hour. P19, Undergraduate, Biomedical Engineering, age 20, multiple times per day, 10 to 20 prompts, 1 to 2 hours. P20, Master's, Operations Research, age 25, multiple times per day, 20 to 50 prompts, 1 to 2 hours.}

\end{table*}

\section{Findings}
Our analysis identified four themes describing how dependency develops and how students become entangled with GenAI in practice from participants' self-reported experience (Table \ref{tab:findings_summary}). Participants described social factors, i.e., social norms, workload expectations, and competition, that made continued use feel necessary in some settings. Sustained use further reinforced dependency at the individual level by reorganizing students’ workflows, contributing to perceived skill atrophy, and creating new needs that required continued GenAI use. 
Motivated by its learning benefits, students integrated GenAI into their cognitive, metacognitive, self-management, and collaborative learning practices. However, this integration imposed costs. Participants performed ongoing work to evaluate and correct GenAI outputs, negotiated boundaries between tasks delegated to GenAI and learning retained for themselves, and disclosed personal information to obtain personalized support.

\begin{table*}[htbp]
\centering
\caption{Summary of Themes and Subthemes in the Findings}
\label{tab:findings_summary}
\setlength{\tblcol}{\dimexpr\textwidth-4\tabcolsep\relax}
\renewcommand{\arraystretch}{1.2}
\begin{tabular}{@{}
  >{\raggedright\arraybackslash}p{0.25\tblcol}
  >{\raggedright\arraybackslash}p{0.30\tblcol}
  >{\raggedright\arraybackslash}p{0.45\tblcol} @{}}
\toprule
\textbf{Theme} & \textbf{Subtheme} & \textbf{Summary} \\
\midrule

\multirow{3}{=}{\textbf{Socially Constructed Dependency}}
& \textbf{Normalized Usage} & Ambient AI use normalizes adoption, making it feel unremarkable.\\
\cmidrule(l){2-3}
& \textbf{Expected Usage} & Academic and workplace environments treat AI use as expected and unavoidable.\\
\cmidrule(l){2-3}
& \textbf{Competitive Usage} & Peers' efficiency raises the baseline, making non-use costly.\\
\midrule

\multirow{3}{=}{\textbf{Self-Reinforcing Dependency}}
& \textbf{Rewired Workflow} & GenAI use became habitual and default in workflow.\\
\cmidrule(l){2-3}
& \textbf{Skill Atrophy} & Weakened skills make unaided work harder, prompting more delegation.\\
\cmidrule(l){2-3}
& \textbf{Created Needs} & Reassurance, free time, and productivity gains become the new baseline, which only continued use can sustain.\\
\midrule

\multirow{3}{=}{\textbf{Entangled Learning \\with GenAI}}
& \textbf{Distributed Information Processing} & Woven into how students process information.\\
\cmidrule(l){2-3}
& \textbf{Meta-cognition and} \newline \textbf{Self System} & Woven into how students evaluate their work, and lowering the threshold to start working.\\
\cmidrule(l){2-3}
& \textbf{GenAI as an Other} & Woven into the relations through which students learn.\\
\midrule

\multirow{3}{=}{\textbf{What Entanglement Demands}}
& \textbf{Patching GenAI's Output} & Ongoing effort to elicit usable output and to verify it can be trusted.\\
\cmidrule(l){2-3}
& \textbf{Negotiating Boundaries around Learning} & Judgment about what to delegate and what to keep, to hold off harm to learning.\\
\cmidrule(l){2-3}
& \textbf{Disclosing to Personalize} & Personalization requires disclosure; participants withhold what they judge risky.\\

\bottomrule
\end{tabular}

\Description{A three-column table summarizing qualitative findings, with columns for theme, subtheme, and summary. Four themes, each with three subthemes. The first theme, Societal Constructed Dependency, contains Normalized Usage, where ambient AI use normalizes adoption and makes it feel unremarkable; Expected Usage, where academic and workplace environments treat AI use as expected and unavoidable; and Competitive Usage, where peers' efficiency raises the baseline and makes non-use costly. The second theme, Self-Reinforcing Dependency, contains Rewired Workflow, where GenAI use became habitual and the default in workflow; Skill Atrophy, where weakened skills make unaided work harder and prompt more delegation; and Created Needs, where reassurance, free time, and productivity gains become the new baseline that only continued use can sustain. The third theme, Entangled Learning with GenAI, contains Distributed Information Processing, woven into how students process information; Meta-cognition and Self System, woven into how students evaluate their work and lowering the threshold to start working; and GenAI as an Other, woven into the relations through which students learn. The fourth theme, What Entanglement Demands, contains Patching GenAI's Output, the ongoing effort to elicit usable output and verify it can be trusted; Negotiating Boundaries around Learning, judgment about what to delegate and what to keep in order to hold off harm to learning; and Disclosing to Personalize, where personalization requires disclosure and participants withhold what they judge risky.}

\end{table*}

\subsection{Socially Constructed Dependency}
\label{findings_soc_dependency}
Rather than a purely personal choice, participants described their GenAI use as shaped by three social forces: use had become normalized in their surroundings, expected by academic and professional environments, and necessary to keep pace with peers. Together, these left little room for individual decisions about whether to use GenAI.

\subsubsection{Normalized Usage} 
\label{findings_normalized_usage}
AI use has been normalized with entangling social discourse and routine practice around it.
Participants' first adoption of genAI was often impacted by the AI hype environment. 
They started using it because it was simply "popular" and because their friends (P02, P08, P09) and "basically everyone" (P11, P13, P16, P18) around them talked about it. In the classroom, peers commonly used GenAI intensively for homework and other learning-related activities (P03, P09, P11, P14, P17, P20). AI usage began as a response to the environment saturated with it.
Beyond passive immersion, participants took part in actively circulating the information, awareness, and discussion around AI.
Participants actively sought out others' practices --- learning from how others used the tools (P01), consulting more experienced users (P20), and exchanging usage notes with friends (P16) --- and positive experiences shared by others motivated them to consider new use cases and try out tricks passed along by peers (P02, P03, P12, P18). 
They also shared practices onward, to friends (P01, P03, P04, P11, P17) and to family members including parents, partners, and siblings across countries and professions (P02, P04, P06). 
P03 recommended that a friend from a language learning club use GenAI for conversation practice; P17 was invited to demonstrate how they use AI in their research, after which their peers began using it more often.
Once these norms settle, the use of GenAI became the transparent background. People simply use GenAI as everyone else does, without thinking much about it (P05). P14 extended this to dependency itself --- a single person's dependency might be a problem, but when everyone shares the dependency and bears its mixed consequences, it becomes unremarkable: 
\begin{quote}
    "\textit{So I've become pretty dependent on it right now. [...] If it was just me, then that's bad. But since everybody has adapted to it, that's where I've become dependent. It's just another tool that people get used to}." (P14)
\end{quote}
Across these accounts, GenAI moved from a hyped novelty to an unremarkable feature of everyday life, with collective adoption serving as the warrant for individual use and erasing individual stress. 

\subsubsection{Expected Usage}
\label{findings_expected}
Participants also reported an implicit expectation of GenAI use pressured students to adopt it in order to keep pace with their coursework and prepare for the job market.
First of all, some believed that higher education systems, especially CS-related classes, have adapted to and encouraged AI use (P07, P11, P12, P14, P16). P12 believed that curricula and workloads are designed on the assumption that students will use AI, making it difficult to keep up otherwise:
\begin{quote}
    "\textit{I don't think I'll be able to keep pace with the curriculum [...] because now there is an expectation [...] that everybody will be using AI. And that's how the assignments, the projects are made out.[...] The amount of time I would have to spend on each of my work will just make it impossible for me to complete all my work on time.}" (P12)
\end{quote}
Expectation also comes from the future job market, as many companies and employers are actively integrating AI, especially in our study within a tech-heavy institution. Participants felt that if they want to land a job later, they had better become proficient with AI now (P01, P05, P16). They believed that employers, driven purely by profit, prioritize efficiency and productivity. 
For profit-driven companies, there is no reason not to use AI, which is far cheaper than hiring another person (P18). 
Those who produce more and better work with AI get jobs, while others are pushed out (P14, P15, P17, P18). 
P17 commented that under such industrialization, employers do not care whether results come from a person or a machine, as long as the product is better:
\begin{quote}
    "\textit{[Employers] don't care that it came from your brain. They care that they gave you a task and you brought them something that's really good. So I think that's the trade-off. I don't think it's good or bad. It's just like industrialization, like some jobs are going to go away, some jobs we're going to need not as many of them as we used to.}" (P17)
\end{quote}
A dillemma exists as a good employee is one who is optimized to use AI efficiently to save the companies from hiring more employees, which means optimized for reducing their job opportunities at the same time. While participants are trying hard to utilize AI better, keep update with AI technically, they are also worried about their jobs might be taken away by AI one day (P08, P14, P16). 
Taken together, participants' GenAI use was significantly shaped by an environmental anticipations and expectation from coursework and job market.

\subsubsection{Competitive Usage}
\label{findings_competitive_usage}
Moreover, participants feel pressured as they believe those who don't use AI will be disadvantaged in comparison with their peers who use GenAI in learning, therefore, they had to keep using.
Some participants expressed the unwillingness to use AI, either because they valued the independence in learning (P16, P17, P20), or because they enjoy the process of learning and doing and did not want GenAI to diminish that satisfaction (P03, P20).
However, given the current circumstances, participants felt pressured to use GenAI in order to keep pace with peers whose assignments were completed more efficiently and whose performance benefited from AI assistance (P14, P16, P18, P20).
Some did try to abstain, but soon gave up (P16, P17). 
P16 initially avoided using GenAI for assignments at the start of the semester, but abandoned that stance after seeing how many hours other students saved on the same work:
\begin{quote}
    "\textit{When I came in this semester, I was like, `[...] I won't have to use AI at all. I want to like maintain my thinking powers.' [...] But seeing other people just do like the same assignment for like 3 hours that you've been taking like 3 days to do, [...] it is tough to fight off that temptation.}" (P16)
\end{quote}
Beyond environmental factors and expectations, comparison with individuals and immediate peer pressure further intensified this atmosphere, making participants' own choice of not using AI less available as an option.

\subsection{Reinforcing Dependency} 
\label{findings_individual_dependency}
Beyond social factors, participants also described changes in their own practices that made continued use feel more likely. These included habitual workflows, perceived atrophying skills, and created needs or benefits they had come to expect. 

\subsubsection{Rewired Workflow}
\label{findings_rewired}
As GenAI has become part of participants' daily learning, they believed that habitual use has rewired their workflows, reinforcing GenAI as the default path.
Participants substituted GenAI for reading textbooks and papers (P03, P19) and for using search engines (P06, P10, P12, P18, P20). 
They described forming a "habit'" (P12) and an "instinct" (P10) of turning to GenAI first for certain purposes (P03, P18). 
This rerouting also shifted where they pay more attention (P02). 
P20 gave an example of habitually consulting GenAI when solving homework problems, rather than returning to the textbook, searching for information, and reasoning independently:
\begin{quote}
    "\textit{Comparing to my bachelor years when I don't really [use] AI, [...] back then, I will think longer and I will really go back to the textbook and search for relevance knowledge to solve the problem questions. But now I would just ask GenAI."} (P20)
\end{quote} 

Although no participant reported having actually stopped using GenAI and reversed this rewired workflow, some believed the rewiring was reversible in principle, though at a cost. They saw returning to non-use as feasible if necessary; after all, that was how their minds had worked before GenAI existed, even if they would rather not go back (P05, P13). P10 believed that they are "partially dependent" on GenAI: their world would not collapse without AI, though it would take time to reset. And P04 expected themselves to readjust within a week. At the same time, participants anticipated real friction, from panic at leaving their comfort zone to the time it would take to return to pre-GenAI ways of learning (P04, P05, P08, P10).

\subsubsection{Perceived Skill Atrophy}
\label{findings_atrophies}
Participants reported that skills they delegated to GenAI began to weaken, and in several cases described this weakening reinforces further reliance.
Many participants are consciously aware of skills deteriorate (P05, P06, P09, P15, P17), as expressed by P06, "\textit{You lose what you don't use.}" 
Participants reported noticing the effect in their own capabilities in brainstorming (P16), reading (P12), writing (P05, P15), and coding (P20). For example, P12 described a reduced ability to work through long documents, feeding files to ChatGPT first and reading it only if the summary shows it is relevant. 
For some, the weakening fed back into further AI use. P16 described the reinforcement loop in learning itself: avoiding the friction of learning something new made that friction greater the next time. P15 gave an example of using GenAI to work out the logical flow of academic writing, then finding themselves stuck more often, ended up using more AI:
\begin{quote}
    ``\textit{I feel like when I write now, I get more stuck than I used to do before. So, that like kind of also like reinforces the usage of GenAI again. Because now I get stuck more, and I gonna ask more, and I don't know, maybe in the future I get stuck even more.}” (P15)
\end{quote}
However, such skill atrophy can also be intentional and selective. P17 described deliberately choosing which skills to maintain and which to let go, preserving their own writing while delegating programming, as their work did not require coding independently. We elaborate on this tension between intentional learning and giving up further in Sec. \ref{findings_boundary}. In sum, when participants delegated work to GenAI, the related skills tended to atrophy, whether unintentionally or by choice. This atrophy in turn encouraged further delegation, creating a self-reinforcing cycle.

\subsubsection{Created Needs}
\label{findings_needs}
Sustained use also created new needs. What GenAI supplied, including reassurance, free time, standard of productivity, became the baseline participants measure their work against, making continued use necessary to maintain it.

First, the use of GenAI brings a sense of \textbf{reassurance} to some participants. They described the comfort of having GenAI always available (P10, P14, P20). 
P14 explained the comfort of knowing an answer will be found quickly; before ChatGPT was widely used, a coding problem meant waiting for office hours.
Over time, several came to use GenAI to verify decisions and confirm nothing had been missed (P10, P13, P16). 
For example, one might run all their emails through GenAI before sending, checking that the tone read as professional and the message came across as intended (P04, P10, P16).
GenAI gave participants a sense of confidence, though often confidence in the tool rather than in themselves (P04, P13, P15). Without it, their confidence in their own decisions dropped (P08, P11, P20).

A second created need was the \textbf{enjoyable free time }GenAI enabled, which participants did not want taken away. GenAI saved a substantial amount of time in daily learning activities (P01, P02, P07, P08), and that time was reallocated to things participants enjoyed: entertainment (P09, P16), physical activities (P16), socializing (P09, P11, P16), "more meaningful stuff" (P15), or simply more sleep (P03, P11).
Having gained that time for things they enjoyed, participants were reluctant to give it up, and keeping it meant keeping GenAI, per P14 described:
\begin{quote}
    "\textit{[GenAI] produce code for you, explain concepts, so that you maintain the same amount of free time [...] You would want more free time, right? So, in that sense, you're dependent on it because you want to have independent free time. It's a relationship.}'' (P14)
\end{quote}

Third, GenAI raised participants' standard of \textbf{productivity }and made that standard convenient to meet. Participants were willing to rely on GenAI for efficiency in schoolwork (P01, P07, P17), and the convenience of finishing quickly was hard to give up (P03, P09, P11, P13, P16) --- especially when busy (P05, P17).
This standard was internalized as an expectation participants held for themselves, such that taking on less work felt like a compromise of their own values (P02, P07, P17).
P17 traced the full cycle: 
\begin{quote}
    "\textit{I get busy. I start to lean on language models more. And then my workload reduces because of that. And then I take on more workload and I start to use them more and more. [...] The standard of productivity that I have to use language models to maintain. And then I don't have a choice because like I've already committed myself to these five projects.}" (P17)
\end{quote}
In each case, gains in emotional reassurance, free time, and work productivity turned into a new standard that participants were reluctant to give up and believed they could maintain only through continued AI use.

\subsection{Entangled Learning with GenAI}
\label{findings_entangled}
\begin{quote}
    "\textit{I think it's the best learning tool I have offered to me because it just makes life easier and more efficient.}" (P07)
\end{quote}
\citet{marzano_new_nodate} argues that learning depends on three interacting mental systems: a cognitive system that processes information; a metacognitive system responsible for goal-setting, planning, monitoring execution, and evaluating outcomes; and a self-system encompassing motivation, beliefs, emotional responses, and perceptions of efficacy, which acts as the filter determining whether engagement occurs at all.

We use these concepts to organize this part of the findings on how participants have been routinely and actively integrating GenAI into their learning in ways they view as beneficial:
GenAI have been entangled with participants' cognitive work as a distributed information processor (Sec.~\ref{findings_info}); it has became part of their metacognitive and self-systems, shaping how they check their work and whether they take it on at all (Sec.~\ref{findings_self}); and, beyond what a framework of individual mental systems can account for, it has been engaged as an \textit{other}, occupying positions in the social relations through which learning happens (Sec.~\ref{findings_tutor}).

\subsubsection{Distributed Information Processing}
\label{findings_info}
A commonly reported GenAI usage in learning is as a distributed information processor. Participants have been entangled with GenAI in the process of finding, filtering, and synthesizing information from various resources. Around what GenAI as a tool enables, they reorganize what count as research or reading task, saving time and improving efficiency in their learning process. 

GenAI has been woven into how participants locate relevant information within the vast informational resources available to them.
Instead of searching for keywords in Google Search or a digital library to locate related information and manually reviewing dozens of links or paper abstracts to decide on relevance, GenAI can automate this process in seconds and give users a summary they can quickly utilize or use to make decisions about further readings (P01, P02, P06, P10, P15, P16).
Beyond locating relevant information, GenAI also enters into how participants process and understand materials, reshaping them through summarization and organization. 
A commonly reported usage is to organize scattered study materials into a study guide, especially before exams (P01, P11, P19).
Another is summarizing research papers, where the summary sets participants' initial orientation to the paper and marks the sections they will read closely
More generally, participants relied on GenAI to break down large bodies of information for closer analysis, such as an unfamiliar code base (P05, P07, P14, P18).
P15 described what happens when finding and organizing information are taken up together, and estimated the difference in time:
\begin{quote}
    "\textit{[Before,] I type in this couple of keywords, I look at papers, and then I have like 30 papers, and I read the abstract, [...] methods, and [...] discussion. So it's going to take me like 30 minutes to an hour for each paper to really understand it. ... [Now only] it takes one to two hours to find something that's relevant, then dig into those that are relevant.}" (P15)
\end{quote}
Furthermore, GenAI can tailor the info to users' specific inquiry. 
Rather than locating a general resource and then working out how it applies, participants receive a response that already assumes their problem, giving them a starting point right away (P06, P08, P11). 
For example, P02 described how AI can directly help them polish emails professionally, saving them the efforts to search for templates online, to think about how to adjust, and finally to change their writings.

\subsubsection{Meta-cognition and Self System}
\label{findings_self}
Beyond the cognitive system, GenAI is also entangled with participants' metacognitive and self-systems. It enters the loops through which participants monitor and evaluate their work at different stages (meta-cognition), and the moments in which they decide whether to begin work at all (self system).

Entangled with metacognition, GenAI enters participants' evaluation before they commit to an approach, and after they produce work. Some participants used GenAI to endorse their ideas or envisioned approaches before committing to them fully. For example, P07 had GenAI check whether their approach was on the right track of the assignment. 
And some had GenAI quickly give a second opinion on the research direction or argument before they commit (P04, P15). 
After completing the work, participants also use GenAI to check outcomes (P03, P07, P16, P17, P18, P20). 
Participants are often too familiar with their own work to find the missing points themselves, and GenAI offers a fresh second perspective that catches blind spots and human errors (P12, P15, P16, P17). 
For P16, it now replaces peers in giving feedback and validating homework.

Entangled with Self System, GenAI lowers the threshold and prompts participants start a task.
When they are stressed with their tight schedule, GenAI could help break down the tasks and schedule within their time limit (P11). 
The generated to-do list could be a good starting point for them to stop procrastinate and begin (P10, P13).
Serving as a starting motor, GenAI keeps participants from the point where they used to give up or stall entirely (P03, P04, P16, P20). 
P16 explained that using GenAI for things they have low motivation or high friction helpful, because because the alternative is doing nothing at all: 
\begin{quote}
    "\textit{I have a lot of friction when it comes to replying to emails. And I think [GenAI] just reduces [the friction] so much [...] Otherwise I really procrastinate replying on an email.}"  (P16)
\end{quote}

\subsubsection{GenAI as an Other} 
\label{findings_tutor}
Learning is also constructed socially \cite{vygotsky1978mind, pea1993distributed}, and GenAI is taken up in those relations. 
Some participants engage it as a study partner, a tutor, and a first reader, positions that professors, TAs, and peers used to hold alone.
They compare it against particular humans available to them and sometimes found AI is more helpful in the learning process, during which the relations reorganize.
Because the interaction happens in natural language, they study with GenAI as they would with a person, discussing material back and forth (P01, P07, P16, P18).
Such conversational interaction affords participants means to get their thoughts out and organize them (P01, P07). 
Conversation also enters how participants review. They have GenAI generate questions and quiz them when preparing for quizzes, interviews, and exams (P10, P11, P14). 
Reviewing homework or slides, participants have GenAI walk them through the material as a tutor or professor would (P01, P07, P09, P13). 
Explanation process is reshaped as well with GenAI customizing explanation for participants' understanding and supporting back and forth conversation for clarification.  
Participants have GenAI simplify complex slides or papers (P02, P06), and fit the explanation to their specific case rather than take it in general (P04, P09, P13, P15, P18). 
Beyond simplification, participants tailor the level and pace at which a topic is explained (P09, P15). 

As GenAI is taken up in these ways, it displaces relations participants previously depended on, along three lines. First, professors and TAs explain in the one way they know, which may not be the way a given student needs (P01, P07, P13). 
GenAI can explain in multiple ways and users can test out one ways that works for them:
\begin{quote}
    "\textit{Professors and the TAs, they understand the topic in the way that they understand it. [...] Because they know it so well, it's hard for them to understand why you wouldn't get it. ... [But with AI,] I can just ask AI to repeat it to me in multiple different ways until it's a way that I understand.}" (P13)
\end{quote}
Second, GenAI reduces the social pressure of asking a human to explain multiple times, or of being judged as asking silly questions (P10, P14, P16).
Lastly, GenAI is considered much more accessible than any human.
It answers participants' questions immediately, anytime and anywhere, saving people the hassle of attending office hours in person and waiting in a long line to be answered (P09, P14), or of sending emails and waiting days for a professor's reply (P14, P15).
GenAI is especially helpful when no one else is available, such as when professors are too busy to give a detailed explanation (P04), or when working under time pressure, especially during late-night crunches when no one is around for help or discussion (P08, P11, P13, P14, P15, P19).

\subsection{What Entanglement Demands} 
\label{findings_labor}
GenAI doesn't automatically make participants' learning better seamlessly. It also takes human efforts to negotiate the usage boundary to aviod hurt learning, to incorporate the GenAI, and to balance the personalization and privacy participants also value.

\subsubsection{Patching GenAI's Output}
\label{findings_Incp}
We use borrow this term from Fox's work \cite{10.1145/3579514}, where they used it to describe continuous calibration, troubleshooting, and repair labor that frontline workers perform to smooth the relationship between AI systems and social and material environment.
In our context, collaborating with GenAI is not straightforward and participants perform an analogous patchwork around GenAI in learning. They need to learn how to better utilize it and to compensate for its limitations.

Getting desirable answers from GenAI takes time, patience, and practice. GenAI does not produce what users want right away; several rounds of testing and refinement are needed (P01, P02, P03, P07, P10, P11, P14, P19).
Providing more context and giving specific, detailed instructions improve GenAI's performance (P01, P02, P06, P07 P19).
P01 described how it takes takes time and patience to get a "perfect" response from GenAI:
\begin{quote}
    "\textit{You always have to play around with [GenAI] before getting the perfect response every time. And it does take a little bit of patience because [...] you have to get context, [...] give it different information for it to [...] get the right response.}" (P01)
\end{quote}
Some participants believe better prompts yield better output (P07, P14), and want to invest time in mastering prompt engineering (P04, P14, P18). Several described iterating on prompts and saving the ones that worked for reuse (P01, P02, P20).
For some GenAI models, prompts can be customized the setting in the app (P01, P04, P20).

Despite all these efforts, GenAI still cannot produce an appropriate output in every context, and human effort is needed to close the remaining gap. For example, participants often tweaked AI's writing when they don't want the text to sound AI-ish (P02, P19). 
Effort also goes into checking that outputs align with expectations (P02, P12, P15, P17). 
When P17 used GenAI to generate scripts for data analysis, they always checked whether the output aligns with their intent. 
Since GenAI hallucinate a lot, they verify the output as well, especially for critical tasks (P02, P06, P17, P20). They confirm with a human (P06, P17) or with another GenAI (P20).
P17 stated the underlying rule directly: "\textit{You need as much oversight over it as the importance of the task requires.}" (P17) For P17 the threshold is set by consequence and by authorship.

\subsubsection{Negotiating Boundary around Learning}
\label{findings_boundary}
Participants are aware that GenAI use can harm their learning, and they drew the boundaries to hold that harm off. What counts as harm, however, varies and depends on what the individual believes they need to retain.
The harms they name range from abusive use, such as having AI automate whole assignments (P05, P06, P09), to more nuanced ones, such as the efficiency AI brings reducing the repetition and time necessary for retention (P09) and deep understanding (P19). 
And even inadvertently --- while using AI for explanation still sounds like students are actively involving, it can still replace the sense-making process that students need to practice and master themselves (P17). 
Some participants regarded that, fundamentally, GenAI is a commercial product appropriated by students. It inherits the commercial product logic to maximize for engagement, rather than students' growth.
The conversational features (P03, P05, P13) and the immediacy of response (P06, P10) are what they take up for learning, but at the same time draw them in longer than intended.
As P03 pointed out, such mechanism is commonly for any big tech company \textit{"optimized to keep you on there for as long as humanly possible or inhumanly possible."}

Acknowledging these potential harms, participants set boundaries, differently, depending on individuals' values. 
Some draw the line by stage, attempting or completing work themselves before involving GenAI (P04, P12, P18). For example, P18 gives GenAI their code only after implementing it, regarding that having AI do the whole thing makes it meaningless and that the material sticks better when done firsthand. 
Others accept using AI earlier on, under the condition of instructing GenAI to not give answers directly, and guide them through the learning process instead (P03, P04, P20). The constraint is what preserves the learning.
Others draw the line by task. Some delegated reading summaries and report writing (P12, P15). 
Others protected exactly those tasks (P04, P07, P10, P19). P10 used GenAI only after writing something themselves, because for them, writing is a way of \textit{"proving that you understand the concepts."} P19 accepted automating functional writing such as email but not creative writing, which holds something matters in a human taking the time to produce art.

The general rationale behind is what the individual deemed as important to learn and should be reserved.
Some reserve what recurs and delegate what does not (P04, P07, P16). P04's rule is to learn anything they expect to use again and P07 described how they categorize efforts they spent on different classes by career relevance: 
\begin{quote}
    "\textit{It's like if the class is meaningful towards me and I need it for my career and obviously I'm gonna pay the most attention [and] effort towards it. But if [...] it's not something that interests me, then I'll probably use GenAI more to help me get just enough understanding to get into class, not doesn't necessarily understand and keep that content with me}." (P07)
\end{quote}
Others reject the premise that need should decide. For them, understanding is what education is for, whether or not the task can be AI-automated (P08, P15, P20). In a similar vein, some believe there are some fundamental abilities human must retain, including reading, critical thinking (P09, P16).

\subsubsection{Disclosing to Personalize}
\label{findings_privacy}

Personalization depends on disclosure. To get customized GenAI answers, sometimes users have to share more information about themselves. The same act that makes the tool useful also puts their information in a company's hands. Participants recognized this but resolved differently.

Some participants believe sharing personal information makes GenAI's answers more personalized and useful --- the more GenAI knows about them, the better its answers, and that its memory lets it learn their preferences over time (P09, P10, P14, P20).
P09 called it "\textit{a secretary that I pay \$20.00 a month for}", and liked that it remembers their major and their habits between conversations. 
This helps most with job applications, where stored personal history supports both interview practice and tailoring of materials in the future (P11, P19). 

Overall, participants reported different levels of personalization and privacy they felt comfortable with, in a spectrum from trying to no-share (P06, P16) to almost no-restriction (P18, P20).
At one end are those who tried their best not to share any personal information or to personalize at all (P06, P16) due to various concerns, including data leakage (P03, P18), distrust in the companies for data security (P02, P06, P07) and commercial profiling (P06). P07 suspected that turning off the model memory option still won't change data selling and sharing by tech companies. 
To protect their privacy, therefore, participants went for different strategies, such as de-identifying information before sending to GenAI (P02, P03, P20) and keeping whole topics out of GenAI entirely (P06).
Some are less concerned: some doubts that withholding data accomplishes anything, since companies like Google already have it (P04, P18), while others are untroubled by how companies use their data as long as it is not leaked (P10, P11).
Similarly, some participants are comfortable sharing whatever is already publicly available about them, such as their name, school, and job-related information, as long as it is not confidential material like financial records or government IDs (P05, P11, P12). For example, P05 shares what relates to their degree when drafting a cover letter, and nothing about family or friends. 
At the other end are those who held back very little (P18, P20) and therefore had limited constrain in information disclosure. P18 listed what Gemini knows about them, from their girlfriend's name to which airlines they fly, and concluded: "\textit{It knows too much. Ridiculous}."
Personalized answers require disclosure, and participants resolve that by sorting information into kinds and withholding what they regarded risky.

\section{Discussion}
Our findings provide an account of the dependent and entangled relationship with GenAI from students' perspectives, regarding how it forms (Sec. \ref{findings_soc_dependency} and Sec. \ref{findings_individual_dependency}), how it is enacted in practice (Sec. \ref{findings_entangled}), and what its costs are (Sec. \ref{findings_labor}). Building on these findings, we first discuss how social factors are associated with the perceived imperative to use GenAI, not only individual dispositions (Sec. \ref{dis_5_1}).
We further draw on theories of entanglement \cite{frauenberger_entanglement_2020, barad_meeting_2007} to reframe dependency as a relational and sociotechnical phenomenon and demonstrates the ontological, epistemological, and ethical challenges that accompany the normalization of GenAI entanglement in higher education (Sec. \ref{dis_5_2}).

\subsection{From Individual Pathology to Social Structure}
\label{dis_5_1}

A growing body of work questions the overpathologization of GenAI dependency \cite{ciudad-fernandez_people_2025, yankouskaya2025can}. Our findings add a social dimension to this critique. 
Below, we first delineate three external social factors that participants reported as propelling their dependency (Sec.~\ref{dis_social_factors}), then discuss its implications for GenAI dependency measurement (Sec. \ref{dis_5_1_2}).

\subsubsection{Social Factors Propelling GenAI Dependency}
\label{dis_social_factors}
Our participants described a state of ``partial" dependency (in P10's word): a mix of problematic over-reliance, in which they delegated more and more decisions to GenAI despite knowing the potential harms; strategic boundaries drawn under certain conditions; and, in some cases, intentional non-use. Such mixed experiences are hard to explain as addiction alone, since participants were able to retain a fair degree of awareness and agency in their dependency on GenAI (Sec. \ref{findings_boundary}). Instead, their accounts point to the important role that sociotechnical conditions play in forming this dependency (Sec. \ref{findings_soc_dependency}). Consider withdrawal, a pattern that addiction-based accounts use to characterize GenAI dependency: students report anxiety and distress when access to GenAI is reduced or unavailable \cite{goh2025generative, li_assistance_2025, ciudad-fernandez_people_2025}. Our participants described similar discomfort, yet they attributed it to social pressures rather than an intrinsic compulsion. They worried about falling behind the workloads that already assume GenAI access, and competition with peers who use it to work faster or better (Sec. \ref{findings_soc_dependency}).

Drawing on these findings, we identify three social factors that propel GenAI dependency. The first is social norms: peers commonly use, and even depend on, GenAI (Sec. \ref{findings_normalized_usage}). While educational GenAI \textit{adoption} studies typically measure others' approval of AI use \cite{budhathoki_chatgpt_2024, strzelecki_use_2024}, our findings suggest that an environment saturated with GenAI use does more than signal approval. It makes exploring "better" ways to use GenAI a routine part of students' practice and normalizes dependency despite its mixed consequences.

The second is production pressure: the belief that required work, whether in school or on the job, cannot be completed without GenAI (Sec. \ref{findings_expected}). Prior research has similarly linked students' GenAI adoption and dependency to academic workload and time pressure \cite{abbas_is_2024, zhang_you_2024, alhur_paradox_2025}, but tends to treat these pressures as preexisting conditions to which students respond by using GenAI. Our participants suggested that the relationship also runs the other way: they perceived GenAI as reshaping the workload itself, as academic and industry expectations increasingly presuppose its use. In their accounts, GenAI is thus not only a response to production pressure but part of what produces it, making dependency the default way to meet production demands.

The third is a rat race. Unlike social norms and production pressure, which can make GenAI use seem normal or necessary, the rat race keeps \textit{reluctant} students using GenAI as well. It is a defensive competition in which participants felt compelled to use GenAI intensively because their peers were using it to gain an advantage (Sec. \ref{findings_competitive_usage}). 
For example, although P18 recognized GenAI's negative effects, they were unwilling to stop using it under current conditions. Yet they said they would be entirely content not to use it if a universal ban placed everyone under the same constraint. P18's reliance, in other words, reflected not their own preference but their expectation that others would keep using GenAI. Similar dynamics have been described in workplace settings \cite{min_ai_2024, schwaeke_new_2025} and in parents' decisions about their children's AI use, where parents may prefer that collectively no child use AI at school yet individually permit their own child's use if they expect other children to use it \cite{bursztyn_social_2025}. Our findings show that students in higher education can be caught in the same trap, sustaining a dependency they would prefer to give up collectively .

Taken together, these factors suggest that GenAI dependency is sustained not only by individual dispositions but also by the social conditions of learning, in which peers normalize heavy use, institutional expectations make it seem necessary, and competition makes opting out costly.

\subsubsection{Implications for Measurement}
\label{dis_5_1_2}
Existing measures of GenAI dependency largely focus on the individual-level (Sec. \ref{lit_problematic}), which risks misattributing socially produced reliance (Sec. \ref{dis_social_factors}) to individual pathology. 
Studies challenging pathologizing accounts have begun to broaden this focus, attending to users' psychological processes and to GenAI's design features \cite{yankouskaya2025can, zhang_you_2024, 10.1145/3613904.3642785}. However, the social and institutional conditions of use remain largely outside how dependency is conceptualized and measured. We therefore propose that measures of GenAI dependency should also take those accounts into consideration.

Here we draw on a precedent from technology-adoption research, which has included social factors in examining technology adoption. One of the most widely used frameworks in this field, the Technology Acceptance Model (TAM), initially focused on perceived usefulness, ease of use, and system use \cite{davis_perceived_1989}, was subsequently extended to include factors such as subjective norms and the perceived mandatoriness of adoption \cite{venkatesh_theoretical_2000}. Other work has also examined which social referents, such as colleagues and supervisors, drive individual adoption \cite{eckhardt_who_2009}, and how pressure from peer organizations drives adoption at the organizational level \cite{flanagin_social_2000}. Studies on GenAI adoption in higher education have likewise found that academic workload, time pressure \cite{abbas_is_2024} and social influence \cite{strzelecki_use_2024} predict student use. Adoption research, in other words, already accepts that social conditions push people toward a technology, yet dependency research tends to read the behavior solely as an individual problem.

Future research in measuring GenAI dependency should identify the social forces that produce or intensify students' reliance on GenAI, then develop instruments that distinguish voluntary use from institutionally expected or competitively compelled use. The three factors in Sec. \ref{dis_social_factors} suggest starting points. For social norms, researchers ask not only \textit{whether} peers approve of GenAI, but also through the perceived \textit{prevalence} of peers' use and dependency. For production pressure, they could ask ask how far students feel they need GenAI to meet academic and workplace expectations. For the rat race, they could measured the fear of falling behind, the perceived costs of not using GenAI, and whether students would use GenAI less if their peers did the same. Since all of these measures rely on self-reports, they could be combined with institutional data, such as course policies on GenAI, assessment formats, and workload. Finally, longitudinal studies could test these measures and track whether social factors deepen dependency over time.

\subsection{What Normalizing GenAI Produces: Students, Learning, and Institutional Responsibility}
\label{dis_5_2}

If GenAI dependency is also socially produced (Sec. \ref{dis_social_factors}), what follows once the it becomes a normalized background in higher education settle?
In the following part, we examine what such normalization means for who or what the \textit{student} is (Sec. \ref{dis_ontology}), what counts as \textit{learning} (Sec. \ref{dis_normalized}), and which \textit{values} higher education produce (Sec. \ref{dis_value}). We then discuss what institutions can do (Sec. \ref{dis_5_2_implication})

\subsubsection{Ontological: Who or What Is the "Student"?} 
\label{dis_ontology}
Technologies do not simply serve pre-existing practices; they reshape the practices and identities of those who use them \cite{frauenberger_-action_2016,verbeek_cyborg_2008, verbeek_beyond_2015, verbeek_morality_2008}. The boundary between human and technology is not given in advance but enacted in particular situations, producing entanglement rather than interaction between two pre-existing, independent entities \cite{frauenberger_entanglement_2020, tholander_vibe_2026, wallach_agencies_2020}.
Our findings provide empirical evidence of such entanglement in higher education through the phenomena of GenAI dependency: students and GenAI were frequently enacted as a single learning entity, with GenAI incorporated into students' cognitive, metacognitive, self-management, social, and collaborative learning practices (Sec. \ref{findings_entangled}). 

At individual level, such entanglement enacted a different kind of selfhood, which can be experienced as empowering in some situations and diminishing in others. Some students consciously delegated previously mastered skills to GenAI while retaining others; as the delegated skills atrophied or became redistributed across the student–GenAI assemblage, students nevertheless came to feel a diminished sense of agency that they "had to" use GenAI in order to work at all (Sec. \ref{findings_atrophies}). Others incorporated GenAI-supported productivity and efficiency positively into their sense of themselves as capable learners (Sec. \ref{findings_rewired} \& Sec. \ref{findings_needs}). 
Prior research documents the similar ambivalent impacts in students' selfhood. Students seek agency and ownership over their work and continually make moral judgments about what particular uses of AI mean for their identities as students \cite{bearman_time_2026};
and some experience feelings of inferiority when they judge ChatGPT's output to equal or exceed their own \cite{kobiella_if_2024}, while others sense a supported self-advocacy in conversations with GenAI through strengthening knowledge of self, knowledge of rights, and communicative capacity \cite{atcheson_id_2025}. 

Such entangled identities also trouble the institution. Academic misconduct, the institutional concern most frequently associated with GenAI  \cite{cotton_chatting_2024, bittle_generative_2025, yusuf_generative_2024}, commonly treat GenAI as external assistance that can be cleanly separated from a student's independent effort and intellectual contribution, a premise that becomes difficult to sustain when knowledge production is already distributed, collaborative, and technologically mediated \cite{luo_jess_critical_2024}. The difficulty is therefore not only that students may use GenAI to cheat, but that the university's conventional unit of assessment—the bounded, independently knowing student—may no longer correspond to the entity performing the learning and producing the work. 

\subsubsection{Epistemological: What Counts as Knowing and Learning?}
\label{dis_normalized}
Our findings further reveals that normalizing GenAI dependency troubles the epistemology in higher education.

First, normalization changes what kinds of intellectual work are recognized as legitimate learning. Students redistributed time and effort away from directly performing learning tasks and toward cultivating a workable relationship with GenAI, learning to prompt, verify, correct, and integrate outputs from systems that were not necessarily designed around educational goals (Sec. \ref{findings_Incp}), echoing a similar shift of critical-thinking work toward information verification, response integration, and task stewardship in research on knowledge workers \cite{lee_impact_2025}. 
The relevant question is whether this redistribution advances the educational purposes of a task or primarily enables students to accommodate the system's limitations.

Second, GenAI may become a taken-for-granted but problematic background against which learning proceeds. Once normalized, its hallucinations \cite{bender_dangers_2021, dahl_large_2024} and biases \cite{madaio2022beyond, gadiraju_i_2023, lin_llm_2025, liu_generation_2024, noble_algorithms_2018} become conditions with which students are routinely expected to learn, while the option of refusing the system becomes increasingly difficult to exercise. Students must then detect, negotiate, and repair these deficiencies in their downstream learning practices. However, such fix work is unreliable. At the individual level, co-writing with an opinionated chatbot can shift people's expressed opinions \cite{jakesch_co-writing_2023}, and generative systems can implant false memories and distort recollection \cite{pataranutaporn_synthetic_2025}.
At the collective level, offloading a substantial share of thinking to GenAI raises concerns about the accumulated homogenization \cite{doshi_generative_2024, wang_futuring_2026, kleinberg_algorithmic_2021} of knowledge production over time.
The relevant question is futher what kinds of power, ideologies, and dominant culture are reinforced in such defaulted AI episteme \cite{sweet_who_2020, keller_rethinking_1996}.

\subsubsection{Ethical and Political: What kinds of Values Are Being Produced?}
\label{dis_value}
The previous two sections examined the ontological and epistemological challenges of normalized GenAI dependency. These challenges are also ethical and political, because neither who students become nor what they come to know is value-neutral \cite{bourdieu1990reproduction, biesta_good_2009}, and deciding what is worth learning is a normative judgment about which purposes and values learning should serve \cite{heersmink_distributed_2018}. In American education, the context of this study, \citet{labaree_public_1997} identifies three competing goals: democratic equality (preparing citizens), social efficiency (training workers), and social mobility (helping individuals compete for advantage).
The normalization of technology is itself political \cite{winner_artifacts_1980}: once a technology becomes ordinary, its assumptions are less likely to be questioned and its costs less likely to be counted. It is therefore worth asking explicitly which goals the normalized GenAI dependency directs us. 

Our findings offer a partial answer. When deciding which skills and learning processes to let go of (Sec. \ref{findings_boundary}), participants consistently privileged efficiency and production. Those values propagated from the labor market through students' perceived need to become employable in the near future (Sec. \ref{findings_expected}), were internalized in students' emphasis on productivity and efficiency in learning and research (Sec. \ref{findings_needs}), and shaped learning practices such as efficient delegation (Sec. \ref{findings_entangled}), which can strip away seemingly inefficient elements that learning benefits from, such as desirable difficulties \cite{bjork_making_nodate}, and productive failures \cite{kapur_productive_2008}. 
At scale, such letting go may amount to deskilling, which under capitalist logic has historically been extractive: as workers' knowledge was encoded into machines and standardized routines, workers lost the capacity to carry out a complete production process, and their autonomy and bargaining power with it \cite{braverman_labor_1998}. Normalized GenAI dependency risks a parallel in higher education. Epistemologically, it may privilege knowledge for production over knowledge for learners; ontologically, it may prepare workers for automated production rather than autonomous living. In \citet{labaree_public_1997}'s terms, such practices serve social efficiency and social mobility well, but it remains an open question whether they serve democratic equality, the preparation of citizens. 

Normalization also hides costs beyond learning, such as privacy. GenAI's personalized support usually relies on students disclosing personal information, but the recipient and conditions of that disclosure matter \cite{malkin_contextual_2023}: sharing personal information with an instructor, a human tutor, or a protected institutional system is not equivalent to exchanging it with a commercial GenAI monopoly.  In our findings, even students who wanted to protect their privacy  from tech companies compromised it as the price of participating in increasingly normalized GenAI practices (Sec. \ref{findings_privacy}). Such disclosure is typically framed as an individual choice governed by informed consent \citet{solove2012introduction}, but this framing tends to obscure the structural conditions that make refusal academically and socially costly (Sec. \ref{findings_soc_dependency}). Without alternatives, students' consent of data sharing can be hardly meaningfully, leaving them vulnerable to data misuse despite their awareness \cite{prinsloo_student_2016, solove2012introduction}. Privacy, then, is another value traded away under normalized GenAI dependency

\subsubsection{Implications for Education and Institution}
\label{dis_5_2_implication}
Taken together, our discussion suggests that responsibility for GenAI dependency does not rest with students alone but is distributed across the sociotechnical system in which they learn, from peers and instructors to institutions, employers, and GenAI vendors. Decisions about GenAI made across this system shape who students become, what counts as learning, which capacities and values higher education reproduces, and who bears the resulting epistemic, cognitive, and privacy costs. Among these actors, institutions are especially well positioned to act: they sit between individual students and broader forces such as labor markets and the technology industry, and they shape the norms, expectations, and guidance through which those forces reach students. Institutions that integrate GenAI therefore take on a responsibility beyond regulating students' use: deciding what kinds of persons, knowledge, and collective life they seek to cultivate \cite{heersmink_distributed_2018, fawns_entangled_2022}. We offer three implications at this level below.

First, we appeal that institutions should resist GenAI-centered hype and judge integration more carefully by considering its effects on learning. Narratives that present AI adoption as inevitable can divert attention from the network power and political economy behind it \cite{vertesi_reckoning_2026}, such as integrating GenAI to serve production rather than students' autonomy and flourishing Sec. \ref{dis_value}. Rather than embracing GenAI uncritically in response to competition among universities and lobbying by tech vendors \cite{selwyn_future_2022}, institutions should examine its actual effects on learning. This is made more pressing by accumulating evidence of reduced brain activity and critical thinking under GenAI use (e.g., \cite{kosmyna_your_2025, lee_impact_2025}). Such an examination should not be limited to what GenAI cannot yet do. It requires asking what good learning and thinking mean for humans regardless of GenAI's capabilities, and what intellectual dispositions help students resist its temptations, such as accepting well-phased but shallow answers \cite{voinea_calculator_2026}. 

Second, institutions should try to articulate which capacities students should retain, even if no definitive answer exists. Without institutional guidance, participants protected some forms of learning and surrendered others, along with their privacy, according to what they believed their social environments expected  (Sec. \ref{findings_boundary}).  
Cognitive extensions, from calculators to Wikipedia to GenAI, inevitably shape the minds of those who learn to use them \cite{heersmink_use_2024}, and concerns about skill atrophy commonly arise before a technology stabilizes. For example, debates over calculators in mathematics education over decades have largely receded \cite{tarr_comparison_2000, ellis_new_2023, heersmink_distributed_2018}, settled by broad agreement that students should still learn basic mathematical principles even though calculators can automate them. For GenAI, no such agreement yet exists about which capacities students must retain, whether creativity, self-regulated learning, or something else \cite{markauskaite_rethinking_2022}. 
Institutions can help build that agreement, and our discussion of social factors (Sec. \ref{dis_social}) can serve as starting points: institutional guidance can itself work as a norm-based intervention, changing the information and expectations that circulate in an environment and the arrangements that sustain them \cite{tankard_norm_2016, bursztyn_social_2017}.
Policies and public debates that make concerns about GenAI's effects on learning visible, for example, may legitimize caution and unsettle the assumption that GenAI in education is both inevitable and necessary (e.g., \cite{nycmayor2026aimoratorium}).

Third, however, top-down guidance cannot capture local nuances, so institutions should also support bottom-up efforts. Our participants used GenAI in varied ways (Sec. \ref{findings_entangled}), and some actively and creatively explored new ways to integrate it into their learning (Sec. \ref{findings_normalized_usage}). Top-down policies struggle to account for such local specificity and to keep pace with a fast-moving technology \cite{seki_participatory_2026, Ghimire_Edwards_2024}. Institutions could support initiatives in which departments, courses, or cohorts, such as first-year undergraduate or graduate students, critically examine when to use GenAI and when not to. GenAI ethics courses, participatory policymaking at the local level, and workshops for open discussion across different stakeholders could all support this approach.

\section{Limitations \& Future Work}
The first limitation of this study stems from its reliance on self-report and self-selection. As discussed in Sec. \ref{method_recruit}, GenAI stigma and social desirability bias may have shaped both what participants shared and who participated. Two features of our design likely reduced, though did not eliminate, these pressures. First, interviews were one-on-one, which may have allowed our participants to speak more openly about problematic reliance and their failure to protect their own agency, in contrast with focus-group settings (e.g., \cite{bearman_time_2026}). Second, several participants grew more comfortable once we confirmed that their data would be anonymized and withheld from their instructors. Future work could build trust over time through longitudinal or ethnographic engagement. Grounded in participants’ accounts of their lived experience, our findings can also inform hypotheses about the factors behind GenAI dependency that future quantitative studies can test empirically.

A second limitation concerns the scope of our sample. Because social context is central to our findings, they should be read as characterizing frequent GenAI use in certain kind of setting, not as generalizable across student populations, institutions, or countries. We recruited from a single STEM-heavy research university in the United States, which shapes our findings in three ways.
In terms of disciplinary composition, most participants were from computing and engineering, where institutional expectations around AI adoption are likely stronger and peer adoption more widespread. While this might present rich cases about GenAI engagement, it may not reflect how students in fields such as art, law, and sociology engage with these tools \cite{archipov2026sosc, morris2026berkeleylaw, von_garrel_artificial_2023}.
In terms of institutional type, a STEM-heavy research university carries different norms around productivity, credentialing, and independent work than a liberal arts college or a community college. The value tension in our findings mirrors the tech industries' emphasis on efficiency and productivity, likely because many students pursue tech careers.
In terms of cultural context, participants' accounts reflect current U.S. discourse around AI and U.S. higher education's emphasis on individual achievement and career preparation.
This setting shaped researchers' interpretation as well: the authors share much of this positioning as discussed in Sec. \ref{positionality}, which influenced the questions we asked and the accounts we were prepared to find intelligible. Future work should examine settings where these conditions differ: disciplines and departments that restrict or prohibit GenAI use, institutions outside the research-university model, and educational cultures outside the United States.

\section{Conclusion}
This study examined how dependency on GenAI develops and is enacted in higher education students’ everyday learning practices. Interviews with 20 frequent GenAI users revealed that this dependency is perceived to be \textit{socially} produced and \textit{individually }reinforced. Although students integrate GenAI into their learning because of its benefits, this entanglement also creates ongoing costs and trade-offs. These findings support an understanding of GenAI dependency enacted in broader socio-technical contexts, requiring corresponding expansions of how GenAI dependency is measured and addressed. We further discuss how normalizing GenAI dependency may reshape learning, its effects on student agency, the kinds of learners we seek to cultivate, and what education may mean. We also present  implications in response to the ethical, institutional and political challenges.


\bibliographystyle{ACM-Reference-Format}
\bibliography{ref}

\end{document}